\documentclass[conference]{IEEEtran}
\IEEEoverridecommandlockouts

\usepackage{amsmath,amssymb,amsfonts,amsthm}
\usepackage{textcomp}

\usepackage{graphicx}
\usepackage{adjustbox}
\usepackage[caption=false,font=footnotesize]{subfig}
\usepackage{float}
\usepackage{capt-of}

\usepackage{booktabs}
\usepackage{colortbl}
\usepackage{diagbox}
\usepackage{multirow}
\usepackage{tabularx}
\usepackage{arydshln}

\usepackage{multicol}
\usepackage[a4paper, total={184mm,239mm}]{geometry}

\usepackage{algorithm}
\usepackage{algpseudocode}
\usepackage{listings}

\usepackage{xcolor}
\usepackage{tikz}
\usepackage{pgfplots}
\usepackage{pgfplotstable}
\pgfplotsset{compat=newest}

\usepackage{cite}
\usepackage{acronym}

\usepackage{hyperref}
\usepackage{cleveref}

\newcommand{\abs}[1]{|#1|}
\newcommand{\card}[1]{|#1|}
\newcommand{\myvec}[1]{\overline{#1}}

\newcommand{\myset}[1]{\mathbb{#1}}

\newcommand{\randvar}[1]{#1}
\newcommand{\share}[2]{\randvar{#1}_{#2}}

\newcommand{\arm}[0]{Arm}
\newcommand{\bdotprod}[0]{BG}
\newcommand{\cw}[0]{ChipWhisperer}
\newcommand{\board}[0]{{CW308T-STM32F3}}
\newcommand{\cpu}[0]{\textsc{Cortex-M4}}
\newcommand{\device}[0]{\textsc{STM32F303RDT6}}
\newcommand{\dotprod}[0]{\textsc{DotProd}}
\newcommand{\lipsixdromel}[0]{LIP6DROMEL}
\newcommand{\honedotprod}[0]{HG1}
\newcommand{\htwodotprod}[0]{HG2}
\newcommand{\mla}[0]{\texttt{mla}}
\newcommand{\mnlib}[0]{\texttt{masked-nn-lib}}
\newcommand{\scope}[0]{\textsc{husky}}

\newacro{cca}[CCA]{Chained Correlation Analysis}
\newacro{conv}[Conv]{Convolutional}
\newacro{cnn}[CNN]{Convolutional Neural Network}
\newacro{dnn}[DNN]{Deep Neural Network}
\newacro{fc}[FC]{Fully Connected}
\newacro{hw}[HW]{Hamming Weight}
\newacro{hd}[HD]{Hamming Distance}
\newacro{isa}[ISA]{Instruction Set Architecture}
\newacro{mac}[MAC]{Multiply and Accumulate}
\newacro{mlp}[MLP]{Multilayer Preceptron}
\newacro{rf}[RF]{Register File}
\newacro{tvla}[TVLA]{Test Vector Leakage Assessment}
\newacro{cpa}[CPA]{Correlation Power Analysis}

\algblock{Input}{EndInput}
\algnotext{EndInput}
\algblock{Output}{EndOutput}
\algnotext{EndOutput}
\newcommand{\Desc}[2]{\item[] \makebox[5em][l]{\textbf{#1}}#2}

\algtext*{EndFor}

\makeatletter
\newcommand{\removelatexerror}{\let\@latex@error\@gobble}
\makeatother

\definecolor{asmInst}{RGB}{120,0,120}
\definecolor{asmComment}{RGB}{90,90,90}

\lstdefinestyle{test_vectors}{
  basicstyle=\ttfamily\scriptsize,
  columns=fullflexible,
  keepspaces=true,
  showstringspaces=false,
  breaklines=false,
  frame=none,
  numbers=none,
  tabsize=2,
  xleftmargin=0pt,
  xrightmargin=0pt,
  aboveskip=-0.8em,
  belowskip=0em,
  comment=[l]{@},
  commentstyle=\color{asmComment},
  morekeywords={
    ldr,ldr.w,
    str,str.w,
    mov,mov.w,movs,
    mul,mul.w,muls,
    mla, smlad,
    add,add.w,adds,
    sub,sub.w,subs,
    eor.w,
    mov.w,
    nop,
    cmp,
    neg,negs,
    push,pop,
    bne,beq,b,bl
  },
  keywordstyle=\color{asmInst}\bfseries
}

\lstdefinestyle{code}{
  basicstyle=\ttfamily\scriptsize, 
  columns=fullflexible,
  keepspaces=true,
  showstringspaces=false,
  breaklines=false,
  frame=none,
  numbers=left,
  numberstyle=\tiny\color{gray},
  numbersep=2pt,
  tabsize=2,
  xleftmargin=1.2em,
  xrightmargin=0pt,
  captionpos=t,
  aboveskip=0pt,
  belowskip=0pt,
  comment=[l]{@},
  commentstyle=\color{asmComment},
  morekeywords={
    ldr,ldr.w, ldrd, str,str.w, mov,mov.w,movs, mul,mul.w,muls,
    mla, smlad, add,add.w,adds, sub,sub.w,subs, eor.w, mov.w,
    nop, cmp, neg,negs, push,pop, bne,beq,b,bl
  },
  keywordstyle=\color{asmInst}\bfseries
}

\lstdefinestyle{paperC}{
  language=C,
  basicstyle=\ttfamily\scriptsize,
  keywordstyle=\bfseries,
  commentstyle=\itshape,
  columns=fullflexible,
  keepspaces=true,
  showstringspaces=false,
  breaklines=true,
  breakatwhitespace=true,
  frame=lines,
  numbers=none,
  tabsize=2,
  linewidth=\columnwidth,
  xleftmargin=0pt,
  aboveskip=0.6em,
  belowskip=0.4em,
  captionpos=t
}

\usepackage{pifont}                               
\definecolor{leak}{RGB}{200,25,35}
\newcommand{\lnum}[1]{\textcolor{leak}{\ding{\numexpr181+#1\relax}}}

\def\BibTeX{{\rm B\kern-.05em{\sc i\kern-.025em b}\kern-.08em
    T\kern-.1667em\lower.7ex\hbox{E}\kern-.125emX}}
    
\begin{document}

\title{SAS: \underline{S}wift \underline{a}nd \underline{S}ecure First-Order Masked Dot Product for Deep Neural Networks}

\author{
\IEEEauthorblockN{Lorenzo Casalino}
\IEEEauthorblockA{CentraleSupélec, Inria, IRISA, CNRS\\
lorenzo.casalino@inria.fr}
\and
\IEEEauthorblockN{Yves Sidi}
\IEEEauthorblockA{CentraleSupélec, Inria, IRISA, CNRS\\
yves.sidi@inria.fr}
\and
\IEEEauthorblockN{Rubén Salvador}
\IEEEauthorblockA{CentraleSupélec, Inria, IRISA, CNRS\\
ruben.salvador@inria.fr}
}

\maketitle

\begin{abstract}
Recent work has studied the application of masking, a formally proven countermeasure, to protect deep neural networks (DNNs) from side-channel weight extraction.
However, state-of-the-art software masking for DNNs does not account for potential security degradation caused by microarchitecture-induced leakage.
In this paper, we show how the core of DNN inference, the dot product between inputs and weights, is potentially exposed to such a problem, and provide a methodology for developing optimised, leakage-free first-order masked dot product gadgets.
Taking an \arm{} \cpu{}-powered \device{} integrated on the \cw{} \board{} as a case study, we first show how the state-of-the-art gadget fails to preserve the expected security guarantees, due to both compiler optimisations and microarchitecture-induced leakage.
Second, we characterise for the first time the side-channel behaviour of the \arm{} \texttt{mla} instruction, which accelerates \emph{multiply-and-accumulate} operations of the dot product.
Third, we propose a methodology that builds on this characterisation to design an efficient, side-channel-secure first-order dot-product gadget.
We assess the information leakage of our gadget using a ChipWhisperer Husky, demonstrating no evidence of leakage up to 3 million power traces while achieving a 33.10\% speed-up compared to the reference, microarchitecture-unaware dot product gadget.
Our gadget provides significant side-channel security improvements when integrated into convolution layers, while incurring a 4.01\% slowdown for a CNN compared to the state-of-the-art reference.
Our work provides a systematic approach to designing efficient, side-channel-secure inference on edge devices.
\end{abstract}


\section{Introduction}

Edge-AI computing offloads \acp{dnn} inference on resource-constrained devices, reducing response time and network traffic, while addressing privacy concerns~\cite{HuckeZSMBR2024}.
The dense and convolution layers of \acp{dnn} mix \emph{weights} and \emph{inputs} through \emph{dot products}, a \ac{mac}-based operation. 
\ac{mac} operations are so widespread that most computing platforms provide native hardware support and specialised hardware/software stacks to accelerate their execution~\cite{lai2018cmsisnn, ARMHelium21}.

However, computations that manipulate the weights can potentially expose information through \emph{physical side channels}.
An attacker probing the power consumption or EM emissions of a device running a \ac{dnn} may efficiently extract its weights from microcontrollers, hardware accelerators or embedded GPUs~\cite{horvathDZB2024}.
State-of-the-art mitigations rely on \emph{time desynchronisation}~\cite{BreieJHB2023}, \emph{neuron execution order shuffling}~\cite{GanesFLJ2023, broschPS2022, PuskaBBH2025}, \emph{multi-party computation}~\cite{HasheRFG2022}, \emph{approximate computing}~\cite{DingGRDF2025a, ZhangZMTZFYL2026}, and \emph{masking}~\cite{DubeyAPCA2022a, athanasiou2022masking, brosch2024masked, shin2026armor, YamasYFF2026} to protect \acp{dnn} against this threat.
Among them, masking is an attractive approach to develop side-channel-resilient \acp{dnn} due to its formal security guarantees.
Athanasiou \emph{et al.} proposed a complete set of first-order masked gadgets to protect software-based networks, such as \acp{mlp} and \acp{cnn}~\cite{athanasiou2022masking}.
However, compiler optimisations and the \emph{microarchitecture} of a processor may nullify the proven security of masking~\cite{balasch2014cost}.
To mitigate these negative effects, developers either disable compiler optimisations or directly design implementations in assembler.
On the other hand, they can characterise the side-channel behaviour of the involved CPU instructions to design a microarchitecture-aware masked implementation~\cite{barenghi2021cortexm, GrandHM2022, MarshPW2022, amiot2026aleakator}.
Mainly studied in the cryptographic context, this discrepancy between the ideal and the microarchitecture-induced leakage behaviour is of utmost relevance to \acp{dnn}, as well.

In this paper, we tackle the problem of providing side-channel-secure implementations of first-order dot-product gadgets free of microarchitecture-induced leakage, to enable swift, secure inference on edge devices.
Our contributions include:
\begin{itemize}
    \item We experimentally prove that the first-order dot product gadget of previous work~\cite{athanasiou2022masking} shows evidence of information leakage with as few as $10$k power consumption traces captured with the ChipWhisperer \scope{} on an \board{} target hosting an \arm{} \cpu{} \device{}.
    \item We experimentally identify the root cause of the observed information leakage in both compiler optimisations and microarchitecture-induced leakage.
    \item We characterise, for the first time, the microarchitecture-induced leakage caused by the \arm{} \mla{} instruction through the use of carefully crafted assembler benchmarks.
    \item We describe a systematic methodology that builds on the \mla{} instruction to design, from a leaking C-compiled gadget and the learned information on \mla{} side-channel behaviour, a first-order \dotprod{} assembler implementation with no evidence of leakage up to $3$M power traces, while achieving a $33.10\%$ speed-up over previous work.
    \item We report significant improvement of the side-channel security of a convolutional layer when integrating our gadget, both as a function call and inlined, and a marginal $4.01\%$ slowdown for a \ac{cnn} with respect to previous work.
\end{itemize}

To promote independent evaluation and foster research on masking for \acp{dnn}, we release the employed analysis tools, gadgets and \ac{dnn} implementations.\footnote{\url{https://doi.org/10.5281/zenodo.25187799}}

\section{Background}
\label{sec:soa}
Masking of order $d$ protects an algorithm by:
(1) encoding every sensitive variable $\randvar{X} \in \myset{F}$ into $d + 1$ random variables $\share{X}{i} \in \myset{F}$ (\emph{shares}), such that $\randvar{X} = \bigoplus_{i = 0}^{d} X_{i}$ (with $\bigoplus$ a group law), and any subset $\{\share{X}{i}\}_{i = 0}^{t < d}$ is statistically independent of $\randvar{X}$;
and (2) replacing each computation with a semantically equivalent operation called \emph{gadget} working on the masked encodings.
Athanasiou et al. provide \emph{arithmetic} gadgets (i.e., $\myset{F} = \myset{Z}_{L}$) to protect \ac{dnn}, proving their security in the $1$-SNI security model~\cite{athanasiou2022masking}: first-order gadgets and their composition are proven secure as long as they leak information on \emph{at most} one share of each sensitive variable.

\Cref{algo:one-sni-dotprod} describes the $1$-SNI \dotprod{} gadget: given in inputs the arithmetic encodings of the $n$-dimension $\myvec{A}, \myvec{B}$ vectors, and given a random variable $\randvar{R}$ drawn from the uniform distribution $\mathcal{U}_{\myset{Z}_{L}}$, the gadget combines the (\emph{cross-})products $\share{\myvec{A}[k]}{i}\cdot\share{\myvec{B}[k]}{j}$ and the products $\share{\myvec{A}[k]}{i}\cdot\share{\myvec{B}[k]}{i}$ to obtain the shares of $\randvar{C}$.
To guarantee the $1$-SNI security, the order of computations dictated by the algorithm must be respected.

\begin{algorithm}[t]
  \caption{1-SNI Dot Product~\cite{athanasiou2022masking}}
  \label{algo:one-sni-dotprod}
  \begin{algorithmic}[1]
\scriptsize
\Desc{Input}{$(\share{\myvec{A}}{0}, \share{\myvec{A}}{1}) , (\share{\myvec{B}}{0}, \share{\myvec{B}}{1}) \in (\myset{Z}^{n}_{L})^2$, $\randvar{R} \xleftarrow{\$} \mathcal{U}_{\myset{Z}_{L}}$}

\Desc{Output}{$(\share{C}{0}, \share{C}{1}) \in \myset{Z}_{L}^{2}$ s.t. $C = \myvec{A} \cdot \myvec{B}$}

\State $\share{C}{0} \gets -\randvar{R}$
\State $\share{C}{1} \gets \randvar{R}$
\For{$k$ from $0$ to $n-1$}
\State $\share{C}{0} \gets ((\share{C}{0} + \share{\myvec{A}[k]}{0}\cdot \share{\myvec{B}[k]}{1}) + \share{\myvec{A}[k]}{1}\cdot \share{\myvec{B}[k]}{0})$
\State $\share{C}{1} \gets ((\share{C}{1} + \share{\myvec{A}[k]}{0}\cdot \share{\myvec{B}[k]}{0}) + \share{\myvec{A}[k]}{1}\cdot \share{\myvec{B}[k]}{1})$
\EndFor
\State \Return $(\share{C}{0}, \share{C}{1})$
\end{algorithmic}
\end{algorithm}

\begin{figure}[]
  \centering
  \includegraphics[width=\columnwidth]{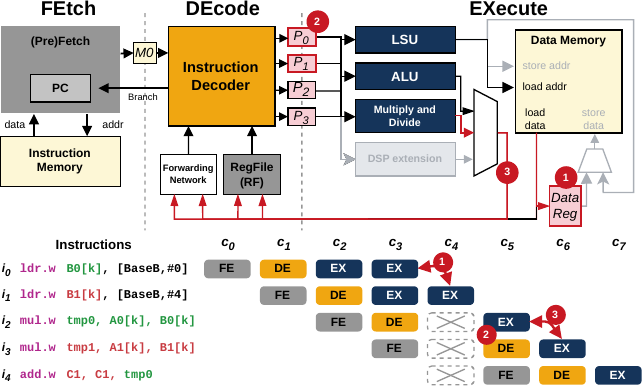}
  \caption{Possible microarchitecture-induced leakage when executing the $1$-SNI \dotprod{} gadget~\cite{athanasiou2022masking} on the \arm{} \cpu{}: consecutive reading of $\share{\myvec{B}[k]}{0}$ and $\share{\myvec{B}[k]}{1}$ from memory (\lnum{1}); consecutive storing of $\share{\myvec{A}[k]}{0}$ and $\share{\myvec{A}[k]}{1}$ to input register $P_{0}$ (respectively, of $\share{\myvec{B}[k]}{0}$ and $\share{\myvec{B}[k]}{1}$ to $P_{1}$) (\lnum{2}); consecutive writing of $\randvar{tmp0}$ and $\randvar{tmp1}$ to \ac{rf} (\lnum{3}).}
  \label{fig:uarch-leakage}
\end{figure}

However, microarchitectural implementation details of a given \ac{isa} may cause violations of $1$-SNI security~\cite{MarshPW2022}.
\figurename~\ref{fig:uarch-leakage} shows a simplified view of the \arm{} \cpu{}~\cite{ARMM4Sheet, ARMM4TRP} microarchitecture, a three-stage (fetch, decode, execute) in-order pipeline, and some of its microarchitectural details: notably, four registers $P_{0-3}$ storing the operands of the (last) decoded instruction~\cite{barenghi2021cortexm, HuangDHZH2025, amiot2026aleakator}, and a register \emph{DataReg} forwarding the last loaded value to the following store instruction~\cite{GrandHM2022, barenghi2021cortexm, MarshPW2022}.

\figurename~\ref{fig:uarch-leakage} exemplifies how the microarchitecture may nullify the security of an \arm{} Thumb-2 implementation of the $\dotprod{}$ gadget (Line 5, \Cref{algo:one-sni-dotprod}).
The load instructions $i_{0}$ and $i_{1}$ read $\randvar{\myvec{B}[k]}$ shares from memory consecutively.
With $\share{\myvec{A}[k]}{0}, \share{\myvec{A}[k]}{1}$ and $\share{C}{1}$ ready in distinct registers, instructions $i_{2}$ and $i_{3}$ compute $\share{\myvec{A}[k]}{0}\cdot\share{\myvec{B}[k]}{0}$ and $\share{\myvec{A}[k]}{1}\cdot\share{\myvec{B}[k]}{1}$, and instruction $i_{4}$ accumulates the first multiplication with $\share{C}{1}$.
Without loss of generality, we assume the implementation keeps variables in distinct registers of the \ac{rf}.
The consecutive memory loads overwrite \emph{DataReg} in $i_{1}$ \texttt{EX} stage, causing the \emph{interaction} of $\randvar{\myvec{B}[k]}$ shares (\lnum{1}). This interaction lets an attacker observe both $\share{\myvec{B}[k]}{0}$ and $\share{\myvec{B}[k]}{1}$ at once, exposing information on $\myvec{B}[k]$, and violating the $1$-SNI property.
A similar effect occurs during the decode of instruction $i_{3}$.
At clock cycle $c_{3}$, the microarchitecture writes $i_{2}$ input operands from the \ac{rf} to $P_{0}$ and $P_{1}$.
Then, at clock cycle $c_{5}$, $i_{3}$ inputs are sent to the same operand registers, letting $\share{\myvec{A}[k]}{0}$ and $\share{\myvec{A}[k]}{1}$ interact and exposing both $\randvar{\myvec{A}[k]}$ (\lnum{2}); the same occurs for $\randvar{\myvec{B}[k]}$.
Finally, the consecutive writing of $i_{2}$ and $i_{3}$'s results, which happens in the \texttt{EX} stage\footnote{\arm{} does not report when register write-back happens. Related work assumes it occurs in the \texttt{EX} stage~\cite{barenghi2021cortexm} or in the following clock cycle~\cite{HuangDHZH2025}. In the absence of more details, we adhere to the first source, although the latter case would not invalidate the example.}, let shares $\randvar{tmp0}$ and $\randvar{tmp1}$ interact (\lnum{3}), revealing both $\myvec{A}[k]$ and $\myvec{B}[k]$, and nullifying the proven security.

Beyond well-documented \emph{register transition-based} leakages~\cite{barenghi2021cortexm, GrandHM2022}, \emph{signal glitching} in the forwarding network and register files~\cite{GigerPM2021,amiot2026aleakator}, and \emph{data parallelism}~\cite{CasalBCH2023} might nullify masking security proofs as well.

To assess specific microarchitecture-induced interactions and the security of $1$-SNI masked implementations, evaluators may rely on the \emph{specific} and \emph{non-specific} \ac{tvla} methodology~\cite{GrandHM2022,SchneM2015a}.
\ac{tvla} uses first-order Welch's t-test to ascertain, with a significance level $\alpha$, if the mean $\mu_{0}, \mu_{1}$ of two populations $T_{0}$ and $T_{1}$, of variance $s_{0}^{2}$ and $s_{1}^{2}$, differ.
The $t$-statistic quantifies the difference of means~\eqref{eq:t-statistic}.

In the \emph{non-specific, fixed-vs-random} version, $T_{0}$ and $T_{1}$ denote the set of traces captured with \emph{fixed} and \emph{random} inputs, respectively, sent in a randomly interleaved fashion to the tested implementation.
In the \emph{specific} version, $T_{0}$ and $T_{1}$ denote the set of traces captured according to the leakage of a target intermediate variable under a given leakage model (e.g., \ac{hw}).
Given $F_{\textrm{t-student}}$ the t-student cumulative distribution function, $S$ the number of trace samples, and $\alpha_{S} = 1-(1-\alpha)^{1/S}$ the corrected significance level~\cite{DingZDSF2018}, 
The test determines the evidence of leakage, with probability $1 - \alpha$, when $t \geq \abs{t_{\alpha_{S}}}$~\eqref{eq:adjusted_ci}.
\noindent
\begin{multicols}{2}
\noindent
\begin{equation}
    t = \frac{\mu_{0} - \mu_{1}}{\sqrt{\frac{s_{0}^{2}}{\card{T_{0}}} + \frac{s_{1}^{2}}{\card{T_{1}}}}}
    \label{eq:t-statistic}
\end{equation}
\begin{equation}
    t_{\alpha_{S}}= F_{\textrm{t-student}}^{-1}(1-\alpha_{S}/2)
    \label{eq:adjusted_ci}
\end{equation}
\end{multicols}

\section{Experimental Setup and Procedure}
We ran our experiments on the \cw{} \board{} target featuring an \arm{} \cpu{}-powered \device{}, clocked at $7.37$MHz, and installed on the CW308 UFO base board.
We captured power-consumption traces via the \cw{} \scope{} and controlled with the \texttt{\cw{}}
python module (commit \texttt{820f1102}).
We configure the \scope{} with default settings (e.g., sampling rate $4\times$ the target clock frequency) and set the gain to $20$dB.

We use the \emph{specific} \ac{tvla} to assess microarchitecture-induced leakage (Section~\ref{sec:microarch-induced-interactions-analysis}), and the \emph{non-specific, fixed-vs-random} variant ($\alpha = 0.0001$) to assess the security of the software implementations under test (Section~\ref{sec:security-assessment-base-c-gadget}, Section~\ref{sec:enhanced-dotprod}).
We generate masked encodings with \texttt{numpy}'s \texttt{integers} (version \texttt{1.26.4}) and send them to the \dotprod{} gadgets running on the \arm{} \cpu{}.
For the microarchitecture-induced leakage assessment and the convolution/\ac{cnn} security assessment, we generate random values on the \arm{} \cpu{} with a Mersenne-based PRNG and the \texttt{xoroshiro128++} PRNG\footnote{\url{https://prng.di.unimi.it/xoshiro128plusplus.c}}, respectively.
We use eShard's \texttt{SCAred} library\footnote{\url{https://github.com/eshard/scared}} (version \texttt{1.1.9}) to compute the non-specific, fixed-vs-random \ac{tvla}.
The assessed software comes and is adapted from Athanasiou et al.'s~\cite{athanasiou2022masking} C-language \texttt{masked-nn-lib}\footnote{\url{https://gitlab.com/athanasiou.k/masked-nn-lib}, commit 3c875024}.
We compile the C-based software with \texttt{arm-none-eabi-gcc} (version \texttt{10.3.1}), optimisation level \texttt{-Os} and compilation options set by \cw{}'s build system.

\section{Security Assessment of the Reference C Gadgets}
\label{sec:security-assessment-base-c-gadget}
\begin{figure}
    \centering
      \subfloat[Unmasked \dotprod{} ($10$k).]{%
        \includegraphics[width=0.5\columnwidth]{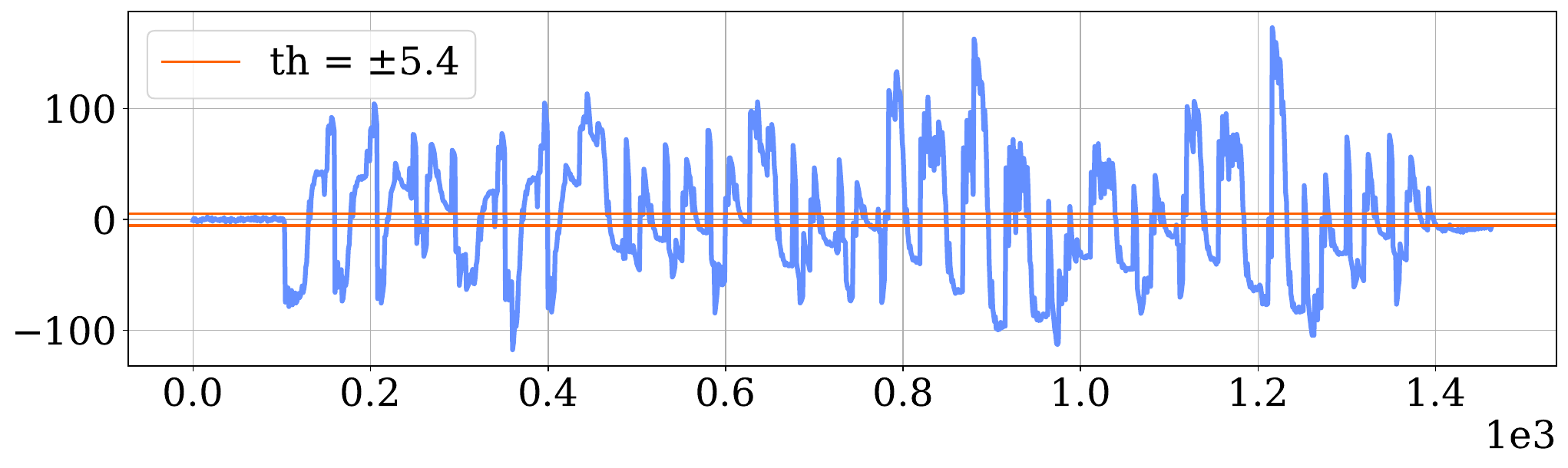}%
        \label{fig:tvla-unmasked-dotprod}%
      }%
      \subfloat[Unmasked \texttt{CL} ($10$k).]{%
        \includegraphics[width=0.5\columnwidth]{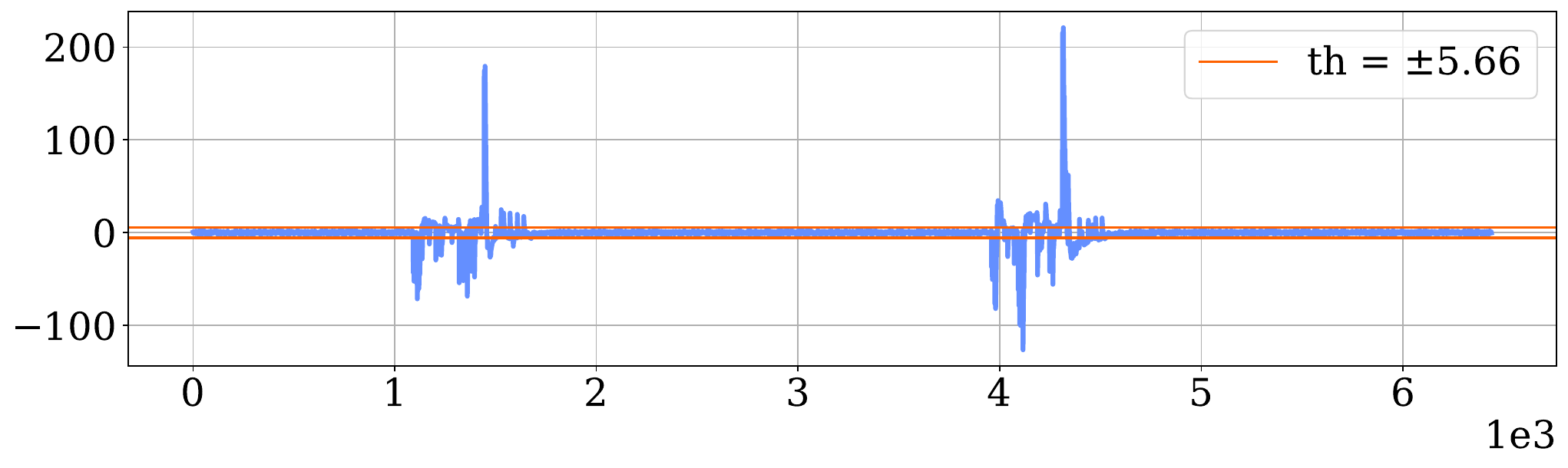}%
        \label{fig:tvla-conv-layer}%
      }
      
      \subfloat[\bdotprod{} (PRNG ON, $10$k).]{%
        \includegraphics[width=0.5\columnwidth]{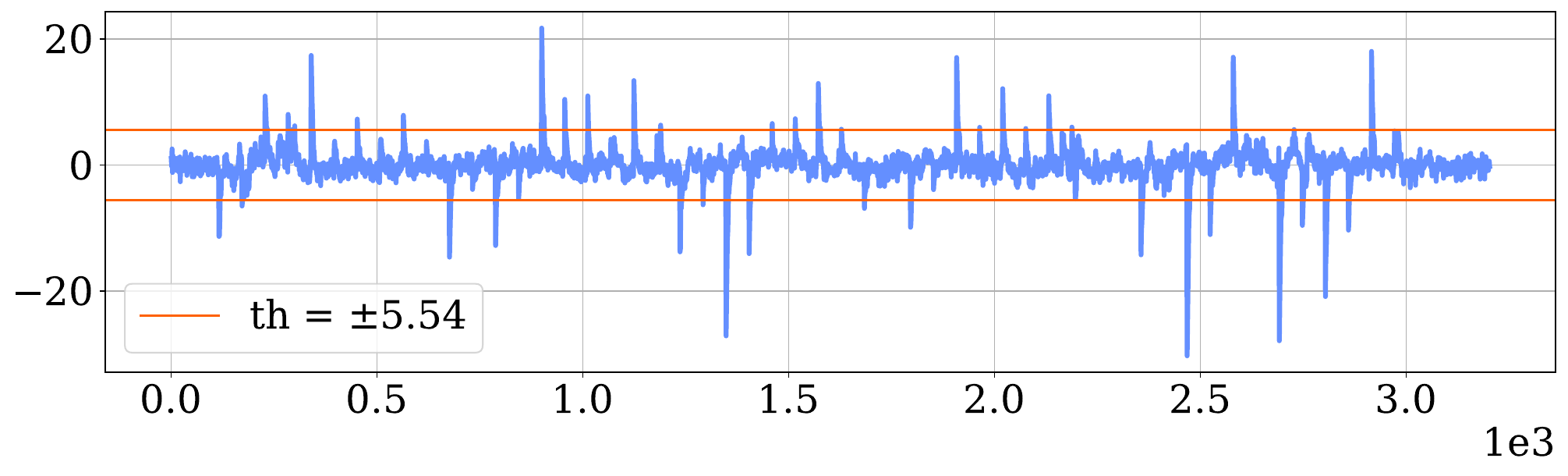}%
        \label{fig:tvla-c-reference}%
      }%
      \subfloat[HG1 (PRNG ON, $10$k).]{%
        \includegraphics[width=0.5\columnwidth]{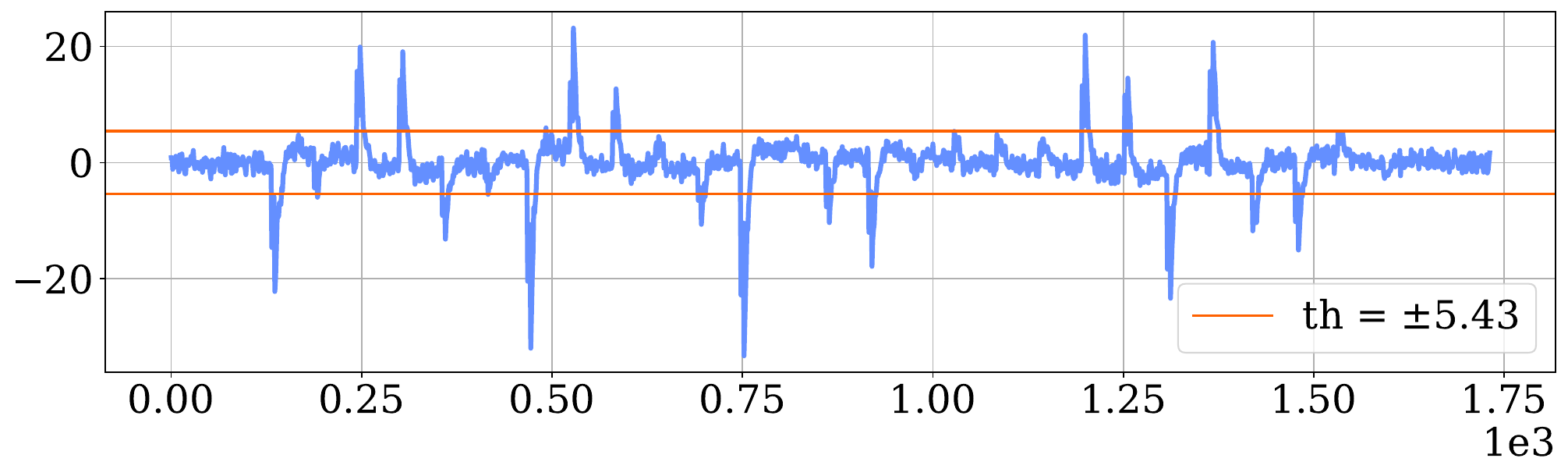}%
        \label{fig:tvla-gadget-h1-prng-on}%
      }
      \caption{TVLA evaluation of the reference C gadgets. \texttt{CL}: Conv. Layer; \texttt{In}: Inlined; \texttt{Fc}: Function Call; (\#k/M) trace count.}
      \label{fig:tvla-evaluations1}
\end{figure}

\mnlib{} provides a complete set of C-based operations and layers, both unmasked and first-order masked, to design fixed-point \acp{mlp} and \acp{cnn} networks.
As expected, the unmasked \dotprod{} (\figurename~\ref{fig:tvla-evaluations1}\subref{fig:tvla-unmasked-dotprod} and a convolutional layer using it (\figurename~\ref{fig:tvla-evaluations1}\subref{fig:tvla-conv-layer}) show clear evidence of first-order leakage with just $10$k traces.
Likewise, although proven $1$-SNI, the masked \dotprod{} gadget (\bdotprod{}) exhibits first-order leakage (\figurename~\ref{fig:tvla-evaluations1}\subref{fig:tvla-c-reference}) with the same number of traces.

Inspecting the compiler-generated \bdotprod{} assembler code (Listing~\ref{lst:baseline-measured-asm})\footnote{For two-address instructions, we indicate their result between parentheses.}, we readily pinpoint potential leakage sources, causing the violation of the $1$-SNI security:
\begin{enumerate}
    \item \textbf{Code transformation}: the C implementation respects the computation orders specified by~\Cref{algo:one-sni-dotprod}, but the generated assembler does not, violating the $1$-SNI proof. For instance, at Line 8, the \texttt{mla} instruction computes $\share{\myvec{A}[k]}{0}\cdot\share{\myvec{B}[k]}{1}$ and adds it to $\share{\myvec{A}[k]}{1}\cdot\share{\myvec{B}[k]}{0}$.
    Similarly, at Line 15 the \texttt{mla} adds $\share{\myvec{A}[k]}{0}\cdot\share{\myvec{B}[k]}{0}$ to $\share{\myvec{A}[k]}{1}\cdot\share{\myvec{B}[k]}{1}$.
    In both cases, the implementation reveals $\myvec{A}[k]$ and $\myvec{B}[k]$;
    \item \textbf{Microarchitecture-induced leakage}: the implementation consecutively reads $\share{\myvec{A}[k]}{0}, \share{\myvec{A}[k]}{1}$ and $\share{\myvec{B}[k]}{0}, \share{\myvec{B}[k]}{1}$ from memory (Lines 4--6)~\cite{barenghi2021cortexm, MarshPW2022}, revealing both $\myvec{A}[k]$ and $\myvec{B}[k]$, violating the proven security.
\end{enumerate}

\begin{figure*}[!t]
\centering
\scalebox{0.85}{
    \begin{minipage}[t]{0.35\textwidth}
        \hrule height 0.8pt \vspace{2pt}
        
        \refstepcounter{lstlisting}
        {\footnotesize\noindent Listing \thelstlisting. Compiler-generated Baseline C Gadget\cite{athanasiou2022masking}\par}
        \label{lst:baseline-measured-asm}
        
        \vspace{2pt}\hrule height 0.4pt\vspace{2pt}
        \input{codes/gadget-baseline}
        \vspace{2pt}\hrule height 0.8pt
    \end{minipage}\hspace{0.015\textwidth}

    \begin{minipage}[t]{0.35\textwidth}
        \hrule height 0.8pt \vspace{2pt}
        
        \refstepcounter{lstlisting}
        {\footnotesize\noindent Listing \thelstlisting. Hardened DotProd Gadget -- Version 1 (\honedotprod{})\par}
        \label{lst:gadget_hg1}
        
        \vspace{2pt}\hrule height 0.4pt\vspace{2pt}
        \input{codes/gadget-hardened-h1}
        \vspace{2pt}\hrule height 0.8pt
    \end{minipage}\hspace{0.015\textwidth}

    \begin{minipage}[t]{0.35\textwidth}
        \hrule height 0.8pt \vspace{2pt}
        
        \refstepcounter{lstlisting}
        {\footnotesize\noindent Listing \thelstlisting. Hardened DotProd Gadget -- Version 2 (\htwodotprod{})\par}
        \label{lst:gadget_hg2}
        
        \vspace{2pt}\hrule height 0.4pt\vspace{2pt}
        \input{codes/gadget-hardened-h2}
        \vspace{2pt}\hrule height 0.8pt
    \end{minipage}
}
\end{figure*}

Beyond the security issues, it is possible to improve \bdotprod{}'s throughput.
Listing~\ref{lst:gadget_hg1} reports \honedotprod{}, a manually modified version of \bdotprod{}, coping with the previously identified leakage sources while optimising its latency. First, it reads each share only once in a secure manner, by interleaving $\share{\myvec{A}[k]}{0}, \share{\myvec{A}[k]}{1}$ with $\share{\myvec{B}[k]}{0}$ and $\share{\myvec{B}[k]}{1}$(Lines 4--7); second, it fuses multiplication and addition into a single \texttt{mla}, combining safely the cross-products (Lines 9--15); third, once the dot product is computed, it safely writes the output shares $C_{0}, C_{1}$ to memory by interleaving them with a memory write of an statistically independent value of $\randvar{C}$~\cite{BelaiCMRRST2025} that we prepared before the \texttt{.loop} (Lines 18--21).

\honedotprod{} executes $47.00\%$ faster than \bdotprod{} (see \Cref{tab:timings} for all latency results).
However, it still exhibits first-order leakage with $10$k traces (\figurename~\ref{fig:tvla-evaluations1}\subref{fig:tvla-gadget-h1-prng-on}).

Since the behaviour of load instructions is well understood for the \cpu{}~\cite{barenghi2021cortexm, MarshPW2022}, and the \device{} does not feature instruction and data caches~\cite{f303rdt6}, we focus on the data-processing part of \honedotprod{}.
Our modification introduced the \texttt{mla} instruction to improve throughput, yet we did not consider the microarchitecture-induced leakage it might introduce.
In the next section, we characterise its side-channel behaviour to guide the design of an efficient, side-channel secure \dotprod{} gadget.

\section{\arm{} \cpu{} \texttt{MLA} Characterisation}
\label{sec:microarch-induced-interactions-analysis}
In \honedotprod{}, each \texttt{mla} multiplies a share of $\randvar{\myvec{A}}[k]$ and $\randvar{\myvec{B}}[k]$, and accumulates the result to a function of multiple shares.
As exemplified in \Cref{sec:soa}, input operands in the same position ((\lnum{2}), \figurename~\ref{fig:uarch-leakage}), and consecutive output writebacks ((\lnum{3}) in \figurename~\ref{fig:uarch-leakage}) may interact and reveal $\randvar{\myvec{A}}[k], \randvar{\myvec{B}}[k]$ and $\randvar{C}[h]$, where $0 \leq h < k$.

Following the approach of previous work~\cite{barenghi2021cortexm, GrandHM2022, MarshPW2022, CasalBCH2023}, we test for microarchitecture-induced input and output interactions through carefully designed code benchmarks, executed and analysed with the \lipsixdromel{} framework~\cite{lip6dromel} (commit \texttt{ec80d0d7}).
For each benchmark, we capture $500$k power traces of $70$ samples, which we analyse via the \emph{specific} \ac{tvla} ($\abs{t_{\alpha_{S}}} \geq \pm 4.82$, \eqref{eq:adjusted_ci}).
We use the \ac{hd} function to model interactions as transitions (e.g., register overwrites)~\cite{barenghi2021cortexm}, and leave the evaluation of other sources of interactions (e.g., signal glitches) to future work.

\subsection{Evaluation Benchmarks}

\begin{figure}[]
\centering
    \scalebox{0.85}{%
    \begin{minipage}{\columnwidth}
        \hrule height 0.8pt \vspace{2pt}
        \refstepcounter{lstlisting}
        {\footnotesize\noindent Listing \thelstlisting. Generic structure of each code benchmark used to characterise the leakage behaviour of the instructions under study on the \arm{} \cpu{}.\par}
        \label{lst:benchmark_template}
        \vspace{2pt}\hrule height 0.4pt\vspace{2pt}
        \input{codes/benchmark-template}
        \vspace{2pt}\hrule height 0.8pt
    \end{minipage}
    }
\end{figure}

Listing~\ref{lst:benchmark_template} reports the generic structure of each benchmark.
A \emph{preamble} loads randomly generated inputs $\randvar{In}_{i}$ into the architectural registers, and two \emph{padding} sections help to pinpoint relevant input/output interactions to the execution of the benchmark.
Two \emph{uarch\_reset} sections prevent unintended interactions between consecutive runs of the same benchmark that could contaminate the observations.
According to empirical observations, in-order microarchitectures reuse the same hardware resources for similar instructions~\cite{BelaiCMRRST2025}.
Hence, we implement these reset sections using an \texttt{mla} sequence with inputs set to zero.
This observation anticipates some of the results we will present, e.g., inputs of back-to-back \texttt{mla}s interact.

The \emph{benchmark\_core} implements a sequence of instructions to test microarchitecture-induced leakage.
We designed each core to (1) understand if a specific interaction between two \texttt{mla} instructions $T_{0}, T_{1}$ occurs, and (2) how to avoid it.
\Cref{tab:benchmarks-cores} reports the six benchmark cores testing interactions between two input operands (\Cref{sec:input_interactions}), and between the outputs of the \texttt{mla}s $T_{0}$ and $T_{1}$ (\Cref{sec:output_interactions}).
Benchmark \texttt{bench-back-to-back} evaluates the input/output interactions when executing $T_{0}$ and $T_{1}$ back to back, whereas the rest assess interactions when interleaving $T_{0}$ and $T_{1}$ with another instruction $I$.
We chose as $I$ the \texttt{add} and \texttt{mul} instruction (benchmarks \texttt{bench-add-mul}), the immediate and register versions of the \texttt{mov} instruction (\texttt{bench-mov-imm} and \texttt{bench-mov-reg}), the \texttt{nop} instruction (\texttt{bench-nop}) and another \texttt{mla} instruction (\texttt{bench-mla}).
If present, we assign a register \texttt{rZ}, which the preamble sets to $0$, as the input and output registers of $I$.
In each benchmark core, all the instructions read and write distinct architectural registers.
\Cref{tab:benchmarks-cores} columns confirm an interaction with '\checkmark', otherwise report a  '-'.
For instructions accepting both 16-bit and 32-bit encodings, we opted for the latter.

\begin{table}
    \setlength{\tabcolsep}{2.4pt}
    \scriptsize
    \centering
    \caption{
    Test vectors and verified input/output interactions on the \arm{} \cpu{}. We use \ac{hd} to evaluate interactions via a specific \ac{tvla} on $500$k power consumption traces.
    }
    \label{tab:benchmarks-cores}
    \scalebox{0.85}{%
    \begin{tabular}{p{4.0cm} c c c c c c c c c c}
        \toprule
         Benchmark Cores & \multicolumn{7}{c}{Operands}\\
         & $\textrm{A}_{0,1}$ & $\textrm{B}_{0, 1}$ & $\textrm{C}_{0, 1}$ & $\substack{\textrm{A}_{0}\\\{\textrm{B,C}\}_{1}}$ & $\substack{\textrm{B}_{0}\\\{\textrm{A,C}\}_{1}}$ & $\substack{\textrm{C}_{0}\\\{\textrm{A,B}\}_{1}}$ & $\textrm{D}_{0, 1}$\\
         \midrule
         \begin{lstlisting}[style=test_vectors]
<bench-back-to-back>:
T0. mla rD0, rA0, rB0, rC0
T1. mla rD1, rA1, rB1, rC1
\end{lstlisting} & \checkmark & \checkmark & \checkmark & - & - & - & \checkmark\\
         \addlinespace[1pt]
         \arrayrulecolor{lightgray}\hdashline
         \addlinespace[1pt]
         \begin{lstlisting}[style=test_vectors]
<bench-add-mul>:
T0. mla   rD0, rA0, rB0, rC0
 I. [add,mul].w rZ , rZ , rZ
T1. mla   rD1, rA1, rB1, rC1
\end{lstlisting} & - & - & \checkmark & - & - & - & \checkmark\\
         \addlinespace[1pt]
         \arrayrulecolor{lightgray}\hdashline
         \addlinespace[1pt]
         \begin{lstlisting}[style=test_vectors]
<bench-mov-imm>:
T0. mla   rD0, rA0, rB0, rC0
 I. mov.w rZ , #0
T1. mla   rD1, rA1, rB1, rC1
\end{lstlisting} & - & \checkmark & \checkmark & - & - & - & \checkmark\\
         \addlinespace[1pt]
         \arrayrulecolor{lightgray}\hdashline
         \addlinespace[1pt]
         \begin{lstlisting}[style=test_vectors]
<bench-mov-reg>:
T0. mla   rD0, rA0, rB0, rC0
 I. mov.w rZ , rZ
T1. mla   rD1, rA1, rB1, rC1
\end{lstlisting} & - & - & \checkmark & - & - & - & \checkmark\\
         \addlinespace[1pt]
         \arrayrulecolor{lightgray}\hdashline
         \addlinespace[1pt]
         \begin{lstlisting}[style=test_vectors]
<bench-nop>:
T0. mla rD0, rA0, rB0, rC0
 I. nop
T1. mla rD1, rA1, rB1, rC1
\end{lstlisting} & \checkmark & \checkmark & \checkmark & - & - & - & \checkmark\\
         \addlinespace[1pt]
         \arrayrulecolor{lightgray}\hdashline
         \addlinespace[1pt]
         \begin{lstlisting}[style=test_vectors]
<bench-mla>:
T0. mla rD0, rA0, rB0, rC0
 I. mla rZ , rZ , rZ , rZ
T1. mla rD1, rA1, rB1, rC1
\end{lstlisting} & - & - & - & - & - & - & -\\
         \addlinespace[1pt]
         \arrayrulecolor{black}
         \bottomrule
    \end{tabular}
    }
\end{table}

\subsection{Input Interactions}
\label{sec:input_interactions}
Column $\textrm{X}_{0, 1}$ (\Cref{tab:benchmarks-cores}) reports whether input operands at the same $\textrm{X}$ position of $T_{0}$ and $T_{1}$ interact.  
Similarly, column $\textrm{X}_{0}\{\textrm{Y,Z}\}_{1}$ reports whether $T_{0}$'s input operand $\textrm{X}$ may interact with $T_{1}$'s operands at positions $\textrm{\{Y, Z\}}$.
$\textrm{X, Y, Z = \{A, B, C\}}$ denote distinct input operands, in the first (A), second (B) or third (C) position in an instruction.

Analysing the results, \texttt{bench-back-to-back} shows interactions between inputs of $T_{0}$ and $T_{1}$ at the same position.
Interleaving $T_{0}$ and $T_{1}$ with an instruction $I$ using one (\texttt{bench-mov-reg}), two (\texttt{bench-add-mul}), and three input registers (\texttt{bench-mla}) removes the interactions between inputs in the corresponding position.
Benchmark \texttt{bench-nop} does not remove any interaction between inputs at the same position, which is consistent with the fact that the \texttt{nop} instruction has no input operands.
Furthermore, none of the benchmarks exhibits an interaction between inputs in different positions.
These observations suggest that the microarchitecture (1) stores \texttt{mla} inputs, during the decode, in the same input registers $P_{0}, P_{1}$ as for other data-processing instructions (\figurename~\ref{fig:uarch-leakage}), and (2) it does not store the \texttt{mla}'s inputs in dedicated microarchitectural registers.
Interestingly, a \texttt{mov.w} immediate (\texttt{bench-mov-imm}), although not using any register as a \texttt{nop} instruction, removes the interaction between the input operands in position A, suggesting that the microarchitecture overwrites the input register $P_{0}$ in the decode stage.

\subsection{Output Interactions}
\label{sec:output_interactions}
Column $\textrm{D}_{0, 1}$ (\Cref{tab:benchmarks-cores}) summarises the observed output interactions\footnote{\lipsixdromel{} can test output interactions only when the outputs are simple expressions of inputs (e.g., \texttt{rD0} = \texttt{rA0}$\oplus$\texttt{rB0}), but not affine transformations represented by \texttt{mla} instructions. For this, we set $T_{0}$ and $T_{1}$'s inputs to $0$, except for \texttt{rA1} set to $1$, such that we can test the interaction between outputs \texttt{rD0}--\texttt{rD1} as the interaction between the inputs \texttt{rC0} and \texttt{rB1}.}
Benchmark (\texttt{bench-back-to-back}) confirms that the outputs of back-to-back \texttt{mla} instructions interact.
Interestingly, we observe that (1) when interleaved with any other instruction than \texttt{mla} (\texttt{bench-add-mul}, \texttt{bench-mov-imm/reg}, \texttt{bench-nop}), \texttt{mla} outputs still interact, and (2) an interleaved \texttt{mla} writing to a different \ac{rf} removes this interaction.
We thus assume that the \cpu{} microarchitecture overwrites a different microarchitectural register for \texttt{mla} that is not shared with the tested instructions.

\subsection{Discussion}
The previous analyses highlight how inputs and outputs of two \texttt{mla} instructions may interact.
On one hand, such interactions may nullify the security of masking, as observed for \honedotprod{}.
On the other hand, as we will show in the next section, these interactions provide the means to enhance \honedotprod{}' security.
Yet, the targeted microarchitecture and side-channel equipment limit these observations and upcoming results to this context. Advanced analysis tools or microarchitectures with a different design may yield different results.

\section{Enhanced First-Order Dot Product Gadget}
\label{sec:enhanced-dotprod}
\begin{figure}
    \centering
      \subfloat[HG2 (PRNG OFF, $10$k).]{%
        \includegraphics[width=0.5\columnwidth]{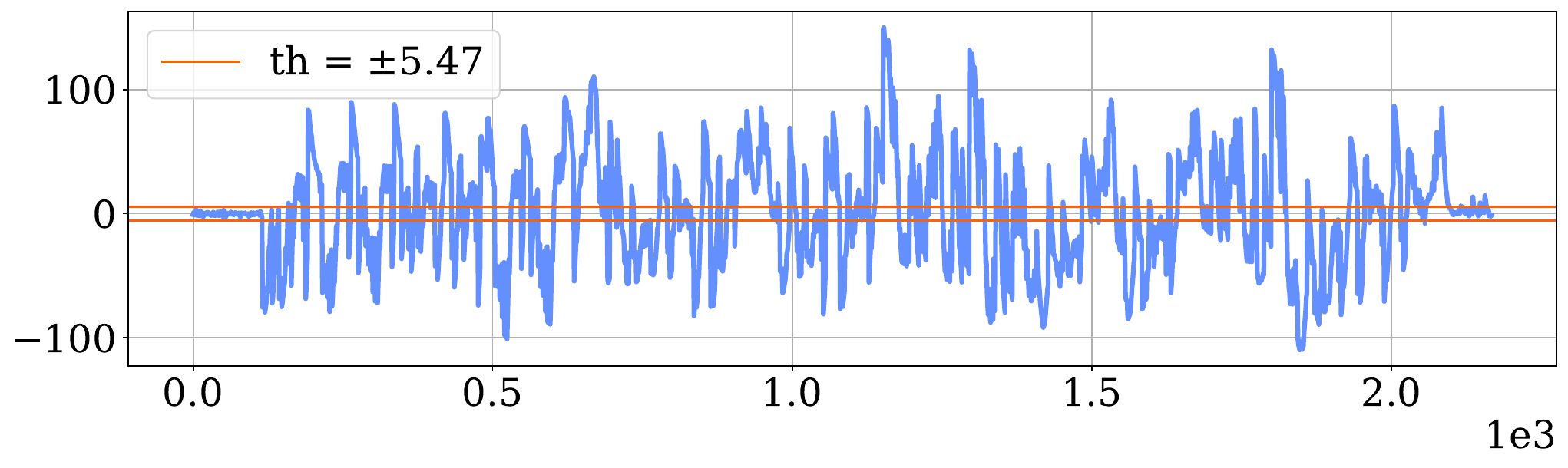}%
        \label{fig:tvla-gadget-h2-prng-off}%
      }%
      \subfloat[HG2 (PRNG ON, $3$M).]{%
        \includegraphics[width=0.5\columnwidth]{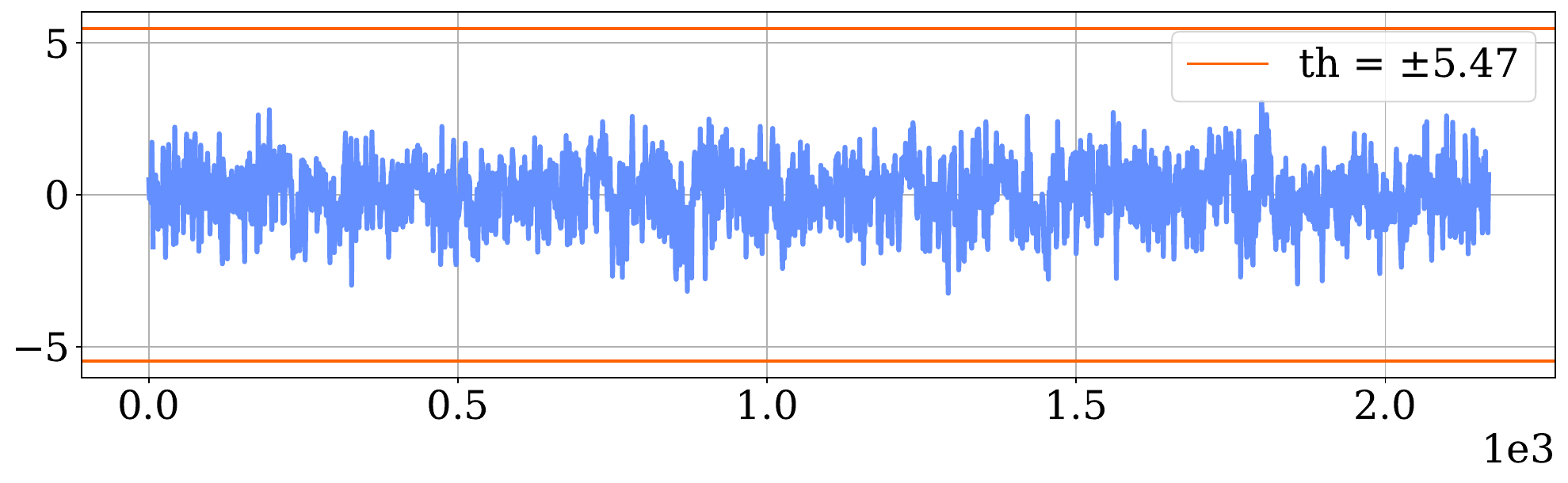}%
        \label{fig:tvla-gadget-h2-prng-on}%
      }
      
      \subfloat[\bdotprod{} \texttt{CL}--\texttt{Fc} (PRNG ON, $10$k).]{%
        \includegraphics[width=0.5\columnwidth]{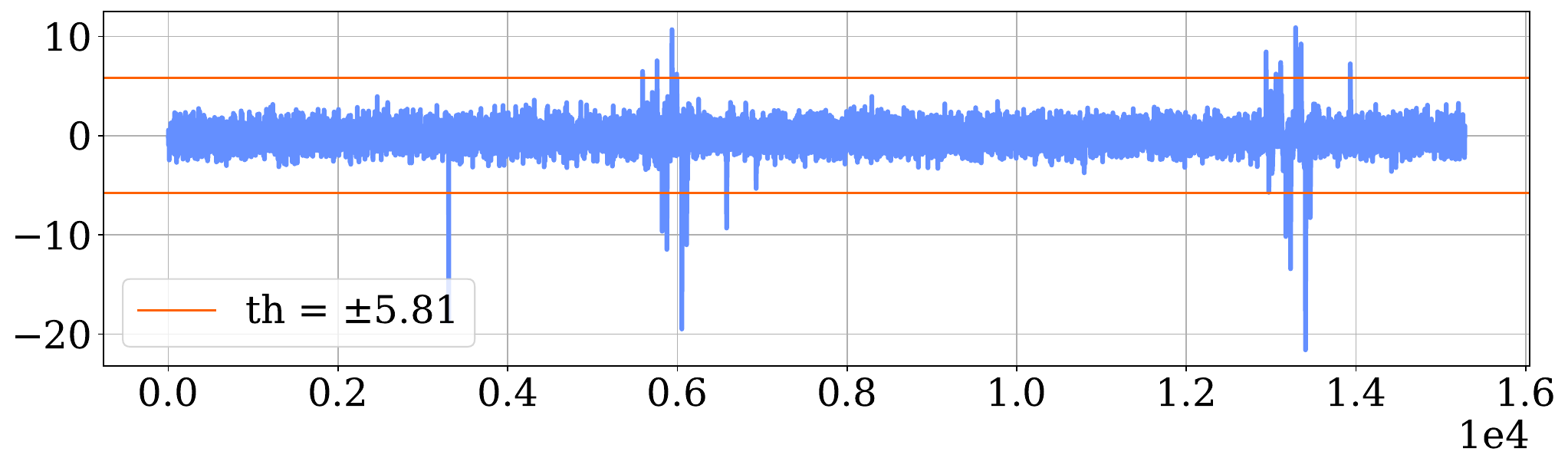}%
        \label{fig:tvla-conv-fn-call-baseline-prng-on}%
      }%
      \subfloat[\bdotprod{} \texttt{CL}--\texttt{In} (PRNG ON, $10$k).]{%
        \includegraphics[width=0.5\columnwidth]{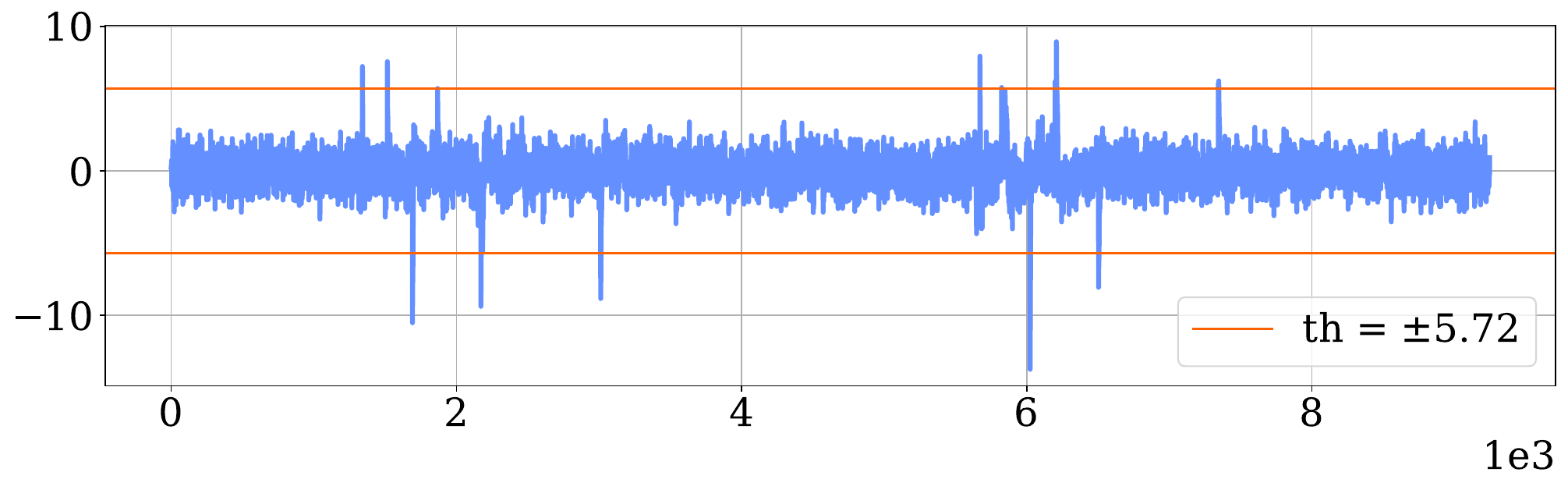}%
        \label{fig:tvla-conv-inlined-baseline-prng-on}%
      }
      
      \subfloat[HG2 \texttt{CL}--\texttt{Fc} (PRNG OFF, $10$k).]{%
        \includegraphics[width=0.5\columnwidth]{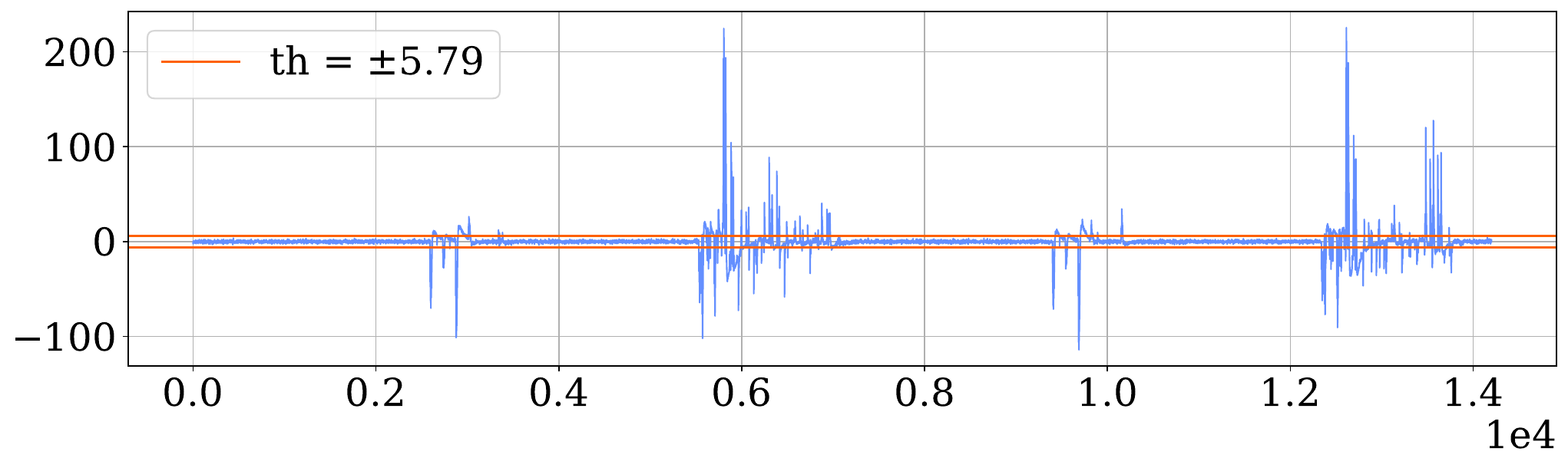}%
        \label{fig:tvla-conv-fn-call-h2-prng-off}%
      }%
      \subfloat[HG2 \texttt{CL}--\texttt{Fc} (PRNG ON, $3$M).]{%
        \includegraphics[width=0.5\columnwidth]{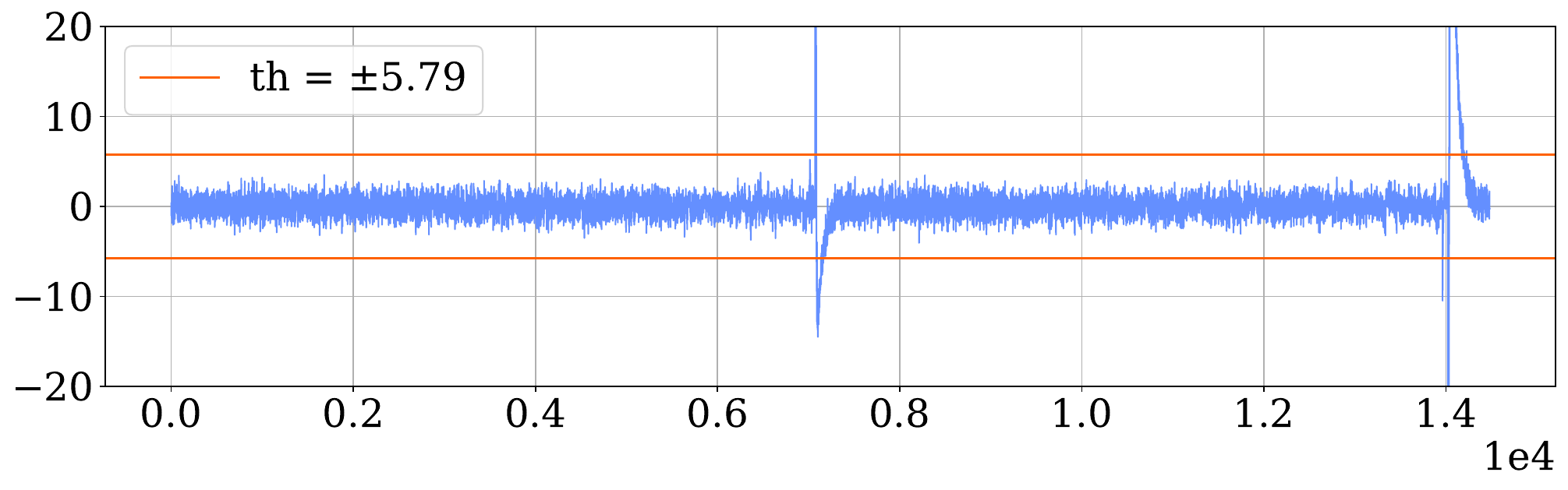}%
        \label{fig:tvla-conv-fn-call-h2-prng-on}%
      }
      
      \subfloat[HG2 \texttt{CL}--\texttt{In} (PRNG OFF, $10$k).]{%
        \includegraphics[width=0.5\columnwidth]{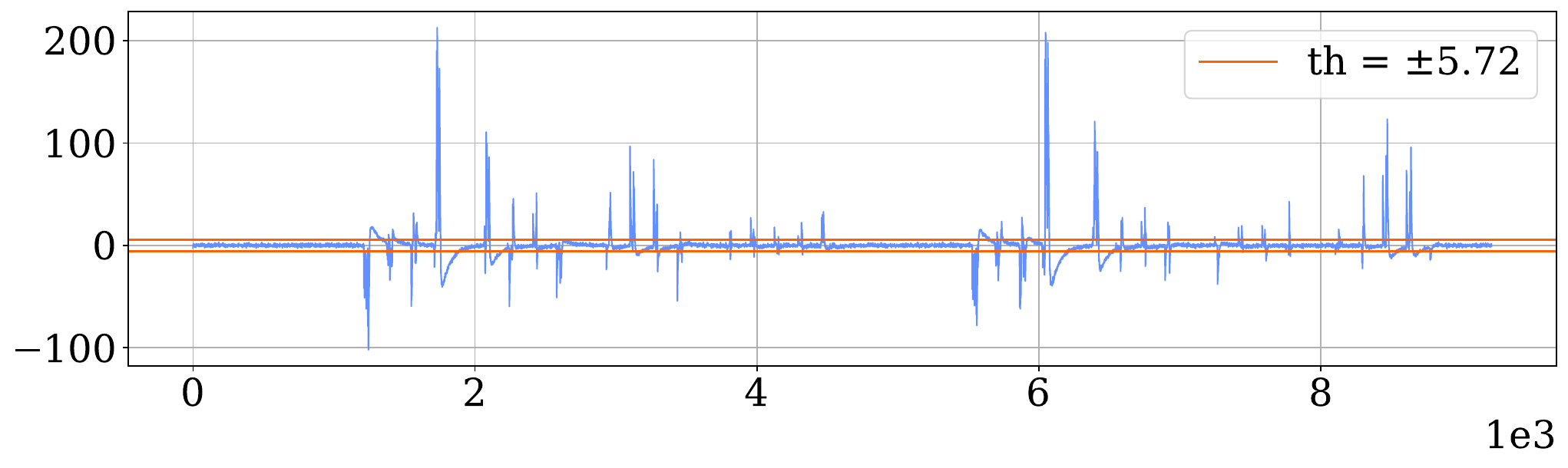}%
        \label{fig:tvla-conv-inlined-h2-prng-off}%
      }
      \subfloat[HG2 \texttt{CL}--\texttt{In} (PRNG ON, $3$M).]{%
        \includegraphics[width=0.5\columnwidth]{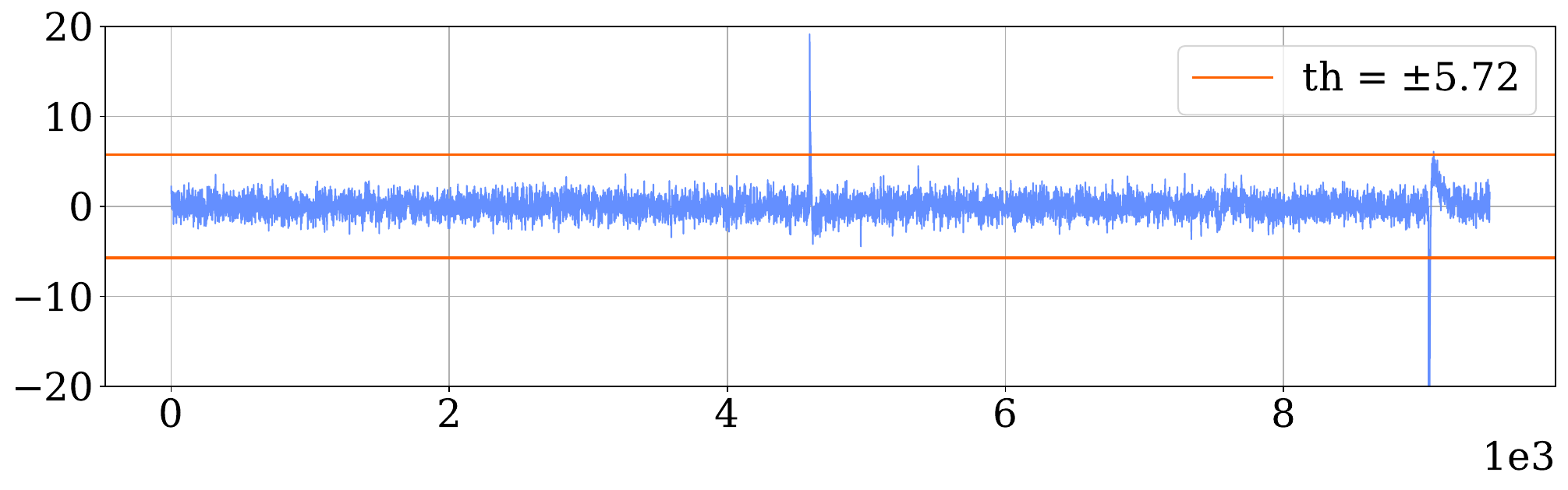}%
        \label{fig:tvla-conv-inlined-h2-prng-on}%
      }
      \caption{TVLA evaluation across unmasked and masked gadget implementations. \texttt{CL}: Conv. Layer; \texttt{In}: Inlined; \texttt{Fc}: Function Call; (\#k/M) trace count.}
      \label{fig:tvla-evaluations2}
\end{figure}

Listing~\ref{lst:gadget_hg2} reports \htwodotprod{}, the security-enhanced version of \honedotprod{}: the \texttt{.loop} integrates additional \texttt{mla} instructions (Line 8, 10, 12, and 14) to remove the interaction between inputs and outputs.
To achieve this mitigation effect, the additional \texttt{mla}s may use constants or fresh random values~\cite{BelaiCMRRST2025}.
To minimise the impact on \htwodotprod{} execution time, we rely on a constant stored in a dedicated register during the function prologue.

\subsection{Security Assessment}
Using the non-specific \ac{tvla}, we assessed the security of the enhanced gadget in \emph{isolation} and \emph{integrated} in the \mnlib{} implementation of a masked convolution layer, both as a function call and inlined through an \text{asm} statement.

Tested in isolation, \htwodotprod{} leaks with $10$k traces when the PRNG is disabled (\figurename~\ref{fig:tvla-evaluations2}\subref{fig:tvla-gadget-h2-prng-off}), whereas it does not show leakage up to $3$M power traces when activating the PRNG (\figurename~\ref{fig:tvla-evaluations2}\subref{fig:tvla-gadget-h2-prng-on}).

As a comparison, we tested the integration of \bdotprod{} into the convolutional layer, which shows evidence of leakage with just $10$k traces (function call, \figurename~\ref{fig:tvla-evaluations2}\subref{fig:tvla-conv-fn-call-baseline-prng-on}; inlined \figurename~\ref{fig:tvla-evaluations2}\subref{fig:tvla-conv-inlined-baseline-prng-on}).
We observe similar results for \htwodotprod{} when the PRNG is off (function call, \figurename~\ref{fig:tvla-evaluations2}\subref{fig:tvla-conv-fn-call-h2-prng-off}; inlined, \figurename~\ref{fig:tvla-evaluations2}\subref{fig:tvla-conv-inlined-h2-prng-off}). Turning the PRNG on, \htwodotprod{} mitigates almost all the leaking samples in the convolution up to $3$M traces, except for two specific points (function call, \figurename~\ref{fig:tvla-evaluations2}\subref{fig:tvla-conv-fn-call-h2-prng-on}; 
inlined \figurename~\ref{fig:tvla-evaluations2}\subref{fig:tvla-conv-inlined-h2-prng-on}).
We attribute them to microarchitecture-induced leakage occurring outside the hardened gadget's computation since (1) we do not observe leakage for \htwodotprod{}, and (2) our integration strategy does not clean the microarchitecture before and after the \htwodotprod{} execution.

\subsection{Performance Assessment}
\begin{table}
    \centering
    \caption{Comparison of unmasked and first-order masked dot product gadgets and CNNs. Latency measured in clock cycles with ARM \cpu{} cycle counter.}
    \label{tab:timings}
    \scalebox{0.85}{%
    \begin{tabular}{l c c c c }
    \toprule
    Program               & $\mu$Arch-aware  & Latency & \multicolumn{2}{c}{Overhead} \\
    &&&Unmasked & \bdotprod{}\\
    \midrule
    \multicolumn{5}{c}{\dotprod{} (27 inputs)}\\
    \arrayrulecolor{lightgray}\hdashline
    \addlinespace[2pt]
    Unmasked~\cite{athanasiou2022masking}         & No             & 348          & -                  & -        \\
    \bdotprod{}~\cite{athanasiou2022masking}      & No             & 783          & +125.00\%          & -        \\
    \honedotprod{} (Ours)                         & Partially      & 415          & +19.25 \%          & -47.00\% \\
    \textbf{\htwodotprod{} (Ours)}                & \textbf{Yes}   & \textbf{524} & \textbf{+50.57\%}  & \textbf{-33.10\%} \\
    \addlinespace[2pt]
    \arrayrulecolor{lightgray}\hdashline
    \addlinespace[2pt]
    \multicolumn{5}{c}{Conv. Layer ($(4\times4) \rightarrow (4\times4)$)}\\
    \arrayrulecolor{lightgray}\hdashline
    \addlinespace[2pt]
    Unmasked   ~\cite{athanasiou2022masking}            & No           & 1,596          & -                  & -       \\
    \bdotprod{}~\cite{athanasiou2022masking} (fn-call)  & No           & 3,807          & +138.53\%          & -       \\
    \textbf{\htwodotprod{} (fn-call)}                   & \textbf{Yes} & \textbf{3,606} & \textbf{+125.94\%} & \textbf{-5.28\%} \\
    \bdotprod{}~\cite{athanasiou2022masking} (inlined)  & No           & 2,298          & +43.98\%           & -       \\
    \textbf{\htwodotprod{} (inlined)}                   & \textbf{Yes} & \textbf{2,357} & \textbf{+47.68\%}  & \textbf{+2.57\%} \\
    \addlinespace[2pt]
    \arrayrulecolor{lightgray}\hdashline
    \addlinespace[2pt]
    \multicolumn{5}{c}{\ac{cnn} ($(4\times4) \rightarrow (3\times3)\times 2 \rightarrow (2\times2)$)}\\
    \arrayrulecolor{lightgray}\hdashline
    \addlinespace[2pt]
    Unmasked~\cite{athanasiou2022masking}               & No           & 4,819           & -                  & -        \\
    \bdotprod{}~\cite{athanasiou2022masking} (fn-call)  & No           & 13,786          & +186.08\%          & -        \\
    \textbf{\htwodotprod{} (fn-call)}                   & \textbf{Yes} & \textbf{13,301} & \textbf{+176.01\%} & \textbf{-3.52\%}  \\
    \bdotprod{}~\cite{athanasiou2022masking} (inlined)  & No           & 7,911           & +64.16\%           & -        \\
    \textbf{\htwodotprod{} (inlined)}                   & \textbf{Yes} & \textbf{8,228}  & \textbf{+70.74\%}  & \textbf{+4.01\%}  \\
    \bottomrule
    \end{tabular}
    }
\end{table}
\Cref{tab:timings} reports the performance overhead of \bdotprod{} and \htwodotprod{}, their integration in a convolutional layer, and in a $4\times4$-input \ac{cnn} with two convolutional layers (layer $1$: $3\times3$ kernel, $2$ output channels; layer 2: $2\times2$ kernel, $1$ output channel).
For accurate performance assessment, we rely on the \cpu{} cycle counter to measure end-to-end execution time in each case.
Our \emph{gadget} significantly reduces by $33.10\%$ the computational overhead characterising masked computations, from a $125.00\%$ of the leaking \bdotprod{} (or $28$ clock cycles per input) down to a $50.57\%$ for our side-channel secure \htwodotprod{} (or $18$ clock cycles per input) with respect to the unmasked \dotprod{}.
Integrated in a \emph{convolutional layer}, our design approach has a minimal impact on the performance with respect to the layer integrating the leaking gadget, with an overhead reduction of $5.28\%$ ($138.53\%, \textrm{\bdotprod{}} \rightarrow 125.94\%, \textrm{\htwodotprod{}}$) when integrated as a function call, and an increase of $2.57\%$ ($43.98\%, \textrm{\bdotprod{}} \rightarrow 47.68\%$ \htwodotprod{}) when inlined.
Similarly, when integrated in the \emph{\ac{cnn}}, we measure a contained performance overhead, with a $3.52\%$ reduction ($186.08\%, \textrm{\bdotprod{}} \rightarrow 176.01\%, \textrm{\htwodotprod{}}$) in the function call case, and a $4.01\%$ increase ($64.16\%, \textrm{\bdotprod{}} \rightarrow 70.74\%, \textrm{\htwodotprod{}}$) when inlined.

\subsection{Discussion}
The use of a dedicated \ac{mac} instruction (e.g., \mla{}), completing in one cycle, instead of using a multiply and an add instruction, has a two-fold advantage: first, with each input fed to the dot product, we save at least one clock cycle per \ac{mac}.
In a first-order \dotprod{} gadget, this translates into, at least, two clock cycles per input, as witnessed by our \honedotprod{}, executing $47.00\%$ faster than the reference gadget \bdotprod{}.
Second, we may trade part of this speed-up, reducing it to $33.10\%$, for security, by carefully inserting \texttt{mla}s that successfully mitigate microarchitecture-induced leakages, up to $3$M traces.
A convolution relying on our gadget effectively contains the cost of masked computations, but with milder performance benefits, which we attribute to the \mnlib{} convolution implementation: inference accounts for only $8.76\%$ (function call) and $12.22\%$ (inlined), while $91.24\%$ (function call) and $87.78\%$ (inlined) relate to input access from memory.
We observe a similar trend with a two-layer \ac{cnn} integrating \htwodotprod{}, with a marginal $4.01\%$ increase in the masked inference time while significantly improving its side-channel security.
Finally, although our gadget does not exhibit leakage, its integration does, highlighting the importance of composition strategies in the overall security of the implementation.

\section{Related Work}
Microarchitecture-induced leakage arises from the physical characteristics of the underlying hardware implementation, with register transitions and signal glitches being common examples.
Related work designed hardware versions of first-order, transition- and glitch-free gadgets to implement fast (up to $3.19\times$ latency overhead), but area-demanding (up to a $23.89\times$ overhead), side-channel secure hardware \ac{dnn} accelerators~\cite{DubeyCA2020a, DubeyAPCA2022a, WuWZ2026}, or to propose instruction set extensions to allow programmers to implement masked neural networks resilient to transition- and glitch-induced leakages at the cost of $1.13\times$ in latency and $2.97\times$ area overhead~\cite{DubeyCVKA2023a}.
Yamasaki et al. use \emph{random register precharging} to provide lightweight protection for systolic-based accelerators~\cite{YamasYFF2026}.
If design constraints prohibit expensive hardware modifications, our work provides a systematic methodology to address the issue from a purely software perspective, and we demonstrate it by efficiently protecting the core of the inference, a favourite target for weight-extraction attacks~\cite{horvathDZB2024}.
Our methodology relies on characterising the side-channel behaviour of the \ac{isa}.
Among several previous works, ours is close to Barenghi et al.'s~\cite{barenghi2021cortexm} and Huang et al's~\cite{HuangDHZH2025}, which consider instructions accelerating DSP workloads.
Yet, while they address cryptosystem security, we specifically focus on \ac{dnn} protection.
Finally, our approach aims at closing the gap between algorithm- and implementation-level security in software, a well-investigated research line in the cryptographic literature.
Related work explores (1) engineering approaches resting on a clear \emph{separation of concerns}, where implementation-level secure gadgets are securely composed~\cite{AbromBBGGJMOS2021, BelaiCMRRST2025}, and (2) \emph{compiler-driven} methods, where the code of gadgets may be optimised and interleaved to maximise the software performance~\cite{SeuscVDVGV2017, TsoupLTP2023, Casal2024, ZeitsM2026}.
Our method adheres to the engineering approach to deliver side-channel-secure inference in software.
The engineering approach facilitates the development of side-channel-secure software but treats gadgets as atomic operations, limiting opportunities for latency-aware code optimisations.
Compiler-driven approaches, which treat gadgets as bundles of instructions, may generate more efficient implementations, although current cryptographic-tailored efforts do not fully mitigate information leakage.

\section{Conclusion and Future Work}
\label{sec:conclusions-future-works}
Compiler optimisations and microarchitecture-induced effects, such as register transitions, may nullify the security of masked software implementations.
In this work, we tackled this problem for the first time directly at the heart of the inference of \acp{dnn}.
Given a C-implemented first-order \dotprod{} gadget, we compiled it for the \arm{} \cpu{} and modified it to mitigate compiler- and microarchitecture-induced leakage.
We guided our modifications by characterising, for the first time, the side-channel footprint of the \arm{} \texttt{mla} instruction.
The enhanced gadget shows no evidence of leakage according to a non-specific \ac{tvla} on $3$M power traces and runs $33.10\%$ faster than the C reference gadget.
Either integrated as a function call or inlined, our gadget significantly improves the side-channel security of convolution layers, with a two-layer \ac{cnn} incurring a $4.01\%$ slower inference than when using the unprotected reference gadget.
Future work may complement our security assessment with formal verification techniques~\cite{amiot2026aleakator}, enhance the implementation-level security of other state-of-the-art gadgets and their integration into the complete DNN implementation to enable side-channel secure end-to-end inference in software, envision efficient and higher-order implementations of \dotprod{} gadgets, and explore the use of DSP instructions (e.g., \arm{} \texttt{smlad}) to further accelerate the designed \dotprod{} gadget for aggressively quantised networks.

\section*{Acknowledgments}
Work funded by the ANR JCJC programme, grant number ANR-21-CE39-0018, project ATTILA.

\bibliographystyle{IEEEtran}
\bibliography{refs}

\begin{thebibliography}{10}
\providecommand{\url}[1]{#1}
\csname url@samestyle\endcsname
\providecommand{\newblock}{\relax}
\providecommand{\bibinfo}[2]{#2}
\providecommand{\BIBentrySTDinterwordspacing}{\spaceskip=0pt\relax}
\providecommand{\BIBentryALTinterwordstretchfactor}{4}
\providecommand{\BIBentryALTinterwordspacing}{\spaceskip=\fontdimen2\font plus
\BIBentryALTinterwordstretchfactor\fontdimen3\font minus \fontdimen4\font\relax}
\providecommand{\BIBforeignlanguage}[2]{{%
\expandafter\ifx\csname l@#1\endcsname\relax
\typeout{** WARNING: IEEEtran.bst: No hyphenation pattern has been}%
\typeout{** loaded for the language `#1'. Using the pattern for}%
\typeout{** the default language instead.}%
\else
\language=\csname l@#1\endcsname
\fi
#2}}
\providecommand{\BIBdecl}{\relax}
\BIBdecl

\bibitem{HuckeZSMBR2024}
J.~Huckelberry, Y.~Zhang, A.~Sansone, J.~Mickens, P.~A. Beerel, and V.~J. Reddi, ``{TinyML Security: Attacks, Defenses, and Open Challenges in Resource-Constrained Machine Learning Systems},'' \emph{ACM Computing Surveys}, 2026, just Accepted.

\bibitem{lai2018cmsisnn}
L.~Lai, N.~Suda, and V.~Chandra, ``{CMSIS-NN: Efficient Neural Network Kernels for Arm Cortex-M CPUs},'' 2018.

\bibitem{ARMHelium21}
{Arm Limited}, \emph{{Lighter Yet Better: Powering Edge Through Armv8.1-M Features}}, Arm Limited, 2021, white paper. \url{https://support.arm.com/documentation/107564/0100}.

\bibitem{horvathDZB2024}
P.~Horv{\'a}th, D.~Lauret, Z.~Liu, and L.~Batina, ``{{SoK}}: {{Neural Network Extraction Through Physical Side Channels}},'' in \emph{33rd {{USENIX Security Symposium}} ({{USENIX Security}} 24)}, 2024, pp. 3403--3422.

\bibitem{BreieJHB2023}
J.~Breier, D.~Jap, X.~Hou, and S.~Bhasin, ``{A Desynchronization-Based Countermeasure Against Side-Channel Analysis of Neural Networks},'' in \emph{Cyber Security, Cryptology, and Machine Learning (CSCML)}.\hskip 1em plus 0.5em minus 0.4em\relax Cham: Springer, 2023, pp. 296--306.

\bibitem{GanesFLJ2023}
K.~Ganesan, M.~Fishkin, O.~Lin, and N.~Enright~Jerger, ``{BlackJack: Secure Machine Learning on IoT Devices through Hardware-Based Shuffling},'' \emph{arXiv preprint arXiv:2310.17804}, 2023.

\bibitem{broschPS2022}
M.~Brosch, M.~Probst, and G.~Sigl, ``Counteract {{Side-Channel Analysis}} of {{Neural Networks}} by {{Shuffling}},'' in \emph{2022 {{Design}}, {{Automation}} \& {{Test}} in {{Europe Conference}} \& {{Exhibition}} ({{DATE}})}, Mar. 2022, pp. 1305--1310.

\bibitem{PuskaBBH2025}
L.~Pu{\v s}k{\'a}{\v c}, M.~Benovi{\v c}, J.~Breier, and X.~Hou, ``{Make Shuffling Great Again: A Side-Channel-Resistant Fisher--Yates Algorithm for Protecting Neural Networks},'' \emph{IEEE Transactions on Very Large Scale Integration (VLSI) Systems}, vol.~33, no.~7, pp. 1959--1971, 2025.

\bibitem{HasheRFG2022}
M.~Hashemi, S.~Roy, D.~Forte, and F.~Ganji, ``{HWGN2: Side-Channel Protected Neural Networks through Secure and Private Function Evaluation},'' in \emph{Security, Privacy, and Applied Cryptography Engineering (SPACE)}.\hskip 1em plus 0.5em minus 0.4em\relax Cham: Springer, 2022, pp. 225--248.

\bibitem{DingGRDF2025a}
R.~Ding, C.~Gongye, D.~Ranney, A.~A. Ding, and Y.~Fei, ``{MACPruning: Dynamic Operation Pruning to Mitigate Side-Channel DNN Model Extraction},'' in \emph{2025 IEEE International Symposium on Hardware Oriented Security and Trust (HOST)}, 2025, pp. 12--22.

\bibitem{ZhangZMTZFYL2026}
L.~Zhang, F.~Zhang, D.~Mu, Y.~Tai, S.~Zhang, X.~Fan, H.~Yang, and Y.~Liu, ``{ApproPower: Characterizing the Power Side-Channel Features of Approximate Multipliers with Symbolic Path Analysis},'' \emph{IEEE Transactions on Computer-Aided Design of Integrated Circuits and Systems}, pp. 1--1, 2026.

\bibitem{DubeyAPCA2022a}
A.~Dubey, A.~Ahmad, M.~A. Pasha, R.~Cammarota, and A.~Aysu, ``{ModuloNET: Neural Networks Meet Modular Arithmetic for Efficient Hardware Masking},'' \emph{IACR Transactions on Cryptographic Hardware and Embedded Systems}, vol. 2022, no.~1, pp. 506--556, 2022.

\bibitem{athanasiou2022masking}
K.~Athanasiou, T.~Wahl, A.~A. Ding, and Y.~Fei, ``{Masking Feedforward Neural Networks Against Power Analysis Attacks},'' \emph{Proceedings on Privacy Enhancing Technologies}, vol. 2022, no.~1, pp. 501--521, 2022.

\bibitem{brosch2024masked}
M.~Brosch, M.~Probst, M.~Glaser, and G.~Sigl, ``{A Masked Hardware Accelerator for Feed-Forward Neural Networks With Fixed-Point Arithmetic},'' \emph{IEEE Transactions on Very Large Scale Integration (VLSI) Systems}, vol.~32, no.~2, pp. 231--244, 2024.

\bibitem{shin2026armor}
W.~G. Shin, J.~Lee, S.~Jung, and H.~Kim, ``{ARMOR: First-Order Masking of Activation and ArgMax Gadgets for Side-Channel Resistant Neural Networks},'' \emph{IACR Transactions on Cryptographic Hardware and Embedded Systems}, vol. 2026, no.~2, pp. 106--131, 2026.

\bibitem{YamasYFF2026}
H.~Yamasaki, K.~Yoshida, Y.~Fukuda, and T.~Fujino, ``{Arithmetic Masking Countermeasure to Mitigate Side-Channel-Based Model Extraction Attack on DNN Accelerator},'' in \emph{Applied Cryptography and Network Security Workshops (ACNS Workshops)}.\hskip 1em plus 0.5em minus 0.4em\relax Cham: Springer, 2026, pp. 94--112.

\bibitem{balasch2014cost}
J.~Balasch, B.~Gierlichs, V.~Grosso, O.~Reparaz, and F.-X. Standaert, ``{On the Cost of Lazy Engineering for Masked Software Implementations},'' in \emph{Smart Card Research and Advanced Applications (CARDIS)}, ser. Lecture Notes in Computer Science, vol. 8968.\hskip 1em plus 0.5em minus 0.4em\relax Cham: Springer, 2014, pp. 64--81.

\bibitem{barenghi2021cortexm}
A.~Barenghi, L.~Breveglieri, N.~Izzo, and G.~Pelosi, ``{Exploring Cortex-M Microarchitectural Side Channel Information Leakage},'' \emph{IEEE Access}, vol.~9, pp. 156\,507--156\,527, 2021.

\bibitem{GrandHM2022}
A.~de~Grandmaison, K.~Heydemann, and Q.~L. Meunier, ``{ARMISTICE: Microarchitectural Leakage Modeling for Masked Software Formal Verification},'' \emph{IEEE Transactions on Computer-Aided Design of Integrated Circuits and Systems}, vol.~41, no.~11, pp. 3733--3744, 2022.

\bibitem{MarshPW2022}
B.~Marshall, D.~Page, and J.~Webb, ``{MIRACLE: MIcRo-ArChitectural Leakage Evaluation: A Study of Micro-Architectural Power Leakage across Many Devices},'' \emph{IACR Transactions on Cryptographic Hardware and Embedded Systems}, vol. 2022, no.~1, pp. 175--220, 2022.

\bibitem{amiot2026aleakator}
N.~Amiot, Q.~L. Meunier, K.~Heydemann, and E.~Encrenaz, ``{aLEAKator: HDL Mixed-Domain Simulation for Masked Hardware and Software Formal Verification},'' \emph{IACR Transactions on Cryptographic Hardware and Embedded Systems}, vol. 2026, no.~2, pp. 132--166, 2026.

\bibitem{ARMM4Sheet}
{Arm Limited}, \emph{{Arm Cortex-M4 Processor Datasheet}}, Arm Limited, 2020, \url{https://support.arm.com/documentation/102832/0100}.

\bibitem{ARMM4TRP}
------, \emph{{Arm Cortex-M4 Processor Technical Reference Manual}}, Arm Limited, 2020, \url{https://support.arm.com/documentation/102832/0100}.

\bibitem{HuangDHZH2025}
F.~Huang, X.~Duan, C.~Hu, M.~Zheng, and H.~Hu, ``{MulLeak: Exploiting Multiply Instruction Leakage to Attack the Stack-optimized Kyber Implementation on Cortex-M4},'' \emph{IACR Transactions on Cryptographic Hardware and Embedded Systems}, vol. 2025, no.~2, pp. 23--68, 2025.

\bibitem{GigerPM2021}
B.~Gigerl, R.~Primas, and S.~Mangard, ``{Secure and Efficient Software Masking on Superscalar Pipelined Processors},'' in \emph{Advances in Cryptology (ASIACRYPT)}, ser. Lecture Notes in Computer Science, vol. 13091.\hskip 1em plus 0.5em minus 0.4em\relax Cham: Springer, 2021, pp. 3--32.

\bibitem{CasalBCH2023}
L.~Casalino, N.~Belleville, D.~Courouss{\'e}, and K.~Heydemann, ``{A Tale of Resilience: On the Practical Security of Masked Software Implementations},'' \emph{IEEE Access}, vol.~11, pp. 84\,651--84\,669, 2023.

\bibitem{SchneM2015a}
T.~Schneider and A.~Moradi, ``{Leakage Assessment Methodology},'' in \emph{Cryptographic Hardware and Embedded Systems (CHES)}.\hskip 1em plus 0.5em minus 0.4em\relax Berlin, Heidelberg: Springer, 2015, pp. 495--513.

\bibitem{DingZDSF2018}
A.~A. Ding, L.~Zhang, F.~Durvaux, F.-X. Standaert, and Y.~Fei, ``{Towards Sound and Optimal Leakage Detection Procedure},'' in \emph{Smart Card Research and Advanced Applications (CARDIS)}.\hskip 1em plus 0.5em minus 0.4em\relax Cham: Springer, 2018, pp. 105--122.

\bibitem{BelaiCMRRST2025}
S.~Bela{\"i}d, G.~Cassiers, C.~Mutschler, M.~Rivain, T.~Roche, F.-X. Standaert, and A.~R. Taleb, ``{SoK: A Methodology to Achieve Provable Side-Channel Security in Real-World Implementations},'' \emph{IACR Communications in Cryptology}, vol.~2, no.~1, p.~4, 2025.

\bibitem{f303rdt6}
{STMicroelectronics}, \emph{{STM32F303xD/E Microcontrollers Datasheet}}, STMicroelectronics, 2016, rev. 5, DocID026415. \url{https://www.st.com/resource/en/datasheet/stm32f303ve.pdf}.

\bibitem{lip6dromel}
A.~de~Grandmaison, K.~Heydemann, and Q.~L. Meunier, ``{LIP6DROMEL},'' \url{https://gitlab.lip6.fr/heydeman/lip6dromel}, 2022.

\bibitem{DubeyCA2020a}
A.~Dubey, R.~Cammarota, and A.~Aysu, ``{{BoMaNet}}: Boolean masking of an entire neural network,'' in \emph{Proceedings of the 39th {{International Conference}} on {{Computer-Aided Design}}}.\hskip 1em plus 0.5em minus 0.4em\relax ACM, pp. 1--9.

\bibitem{WuWZ2026}
L.~Wu, L.~Wu, and X.~Zhang, ``{{BoMa-MAC}}: {{A Boolean-Masked Multiply-Accumulate Unit}} for {{Secure DNN Accelerators}},'' \emph{IEEE Transactions on Circuits and Systems I: Regular Papers}, pp. 1--14.

\bibitem{DubeyCVKA2023a}
A.~Dubey, R.~Cammarota, A.~Varna, R.~Kumar, and A.~Aysu, ``{Hardware-Software Co-design for Side-Channel Protected Neural Network Inference},'' in \emph{2023 IEEE International Symposium on Hardware Oriented Security and Trust (HOST)}, 2023, pp. 155--166.

\bibitem{AbromBBGGJMOS2021}
A.~Abromeit, F.~Bache, L.~A. Becker, M.~Gourjon, T.~G{\"u}neysu, S.~Jorn, A.~Moradi, M.~Orlt, and F.~Schellenberg, ``{Automated Masking of Software Implementations on Industrial Microcontrollers},'' in \emph{2021 Design, Automation and Test in Europe Conference and Exhibition (DATE)}, 2021, pp. 1006--1011.

\bibitem{SeuscVDVGV2017}
H.~Seuschek, F.~De~Santis, and O.~M. Guillen, ``{Side-Channel Leakage Aware Instruction Scheduling},'' in \emph{Proceedings of the Fourth Workshop on Cryptography and Security in Computing Systems (CS2)}.\hskip 1em plus 0.5em minus 0.4em\relax New York, NY, USA: ACM, 2017, pp. 7--12.

\bibitem{TsoupLTP2023}
R.~M. Tsoupidi, R.~Casta{\~n}eda~Lozano, E.~Troubitsyna, and P.~Papadimitratos, ``{Securing Optimized Code Against Power Side Channels},'' in \emph{2023 IEEE 36th Computer Security Foundations Symposium (CSF)}, 2023, pp. 340--355.

\bibitem{Casal2024}
L.~Casalino, ``{(On) The Impact of the Micro-architecture on Countermeasures against Side-Channel Attacks},'' Ph.D. dissertation, Sorbonne Universit{\'e}, 2024.

\bibitem{ZeitsM2026}
J.~Zeitschner and A.~Moradi, ``{CoMEMS: Coping with Micro-Architectural Effects on Masked Software},'' \emph{IACR Transactions on Cryptographic Hardware and Embedded Systems}, vol. 2026, no.~3, pp. 1177--1204, 2026.

\end{thebibliography}

\end{document}